\documentclass[journal,twocolumn]{IEEEtran}
\ifCLASSINFOpdf
  \usepackage[pdftex]{graphicx}
  \graphicspath{{../pdf/}{../jpeg/}}
  \DeclareGraphicsExtensions{.pdf,.jpeg,.png}
\else
  \usepackage[dvips]{graphicx}
  \graphicspath{{../eps/}}
  \DeclareGraphicsExtensions{.eps}
\fi
\usepackage{color}
\usepackage{epsfig}
\usepackage{booktabs}
\usepackage{epstopdf}
\usepackage{amssymb}
\usepackage{mathtools}
\usepackage{algorithm}
\usepackage{algpseudocode}
\usepackage{array}
\usepackage{mdwmath}
\usepackage{mdwtab}
\usepackage{bm}
\usepackage{mathrsfs}
\usepackage{epsfig}
\usepackage{subfigure}
\usepackage{amsmath}
\usepackage{mathrsfs}
\usepackage{cite}
\usepackage{url}
\usepackage{tikz}
\usepackage{soul}
\usetikzlibrary{quantikz}

\DeclareGraphicsExtensions{pst,eps}
\graphicspath{{./fig/}}

\newcommand{\qQ}{{\bf Q}}
\newcommand{\qh}{{\bf h}}

\newcommand{\qx}{{\bf x}}
\newcommand{\qs}{{\bf s}}
\newcommand{\qR}{{\bf R}}

\newcommand{\qg}{\bm{g}}

\newcommand{\qt}{\bm{t}}

\graphicspath{{fig/}}
\newcommand{\be}{\begin{equation}} \newcommand{\ee}{\end{equation}}
\newcommand{\bea}{\begin{eqnarray}} \newcommand{\eea}{\end{eqnarray}}

\begin{document}

\title{Scalable Decomposition-based Quantum Optimization for  Wireless Communications: Algorithm and Evaluation}
\author{Gan Zheng,~\IEEEmembership{Fellow,~IEEE,} and Ioannis Krikidis,~\IEEEmembership{Fellow,~IEEE}
\thanks{G. Zheng is with School of Engineering, University of Warwick, Coventry, CV4 7AL, UK (email: gan.zheng@warwick.ac.uk).}
\thanks{I. Krikidis is with Department of Electrical and Computer Engineering, University of Cyprus,  Nicosia, 1678, Cyprus (email:  krikidis.ioannis@ucy.ac.cy).}
\thanks{This project was   supported in part by the UK National Quantum Computing Centre [NQCC200921], which is a UKRI Centre and part of the UK National Quantum Technologies Programme (NQTP), and the European Research Council (ERC) under the European Union’s Horizon Europe programme (QUARTO, Grant Agreement No. 101241675). }
}

\maketitle
\begin{abstract}
This paper studies   large-scale   quadratic unconstrained Ising optimization   problems in wireless communications by exploiting the small-scale quantum approximate optimization algorithm (QAOA) that can be reliably executed on a Noisy Intermediate-Scale Quantum (NISQ) device. We propose an iterative hybrid partition   method that effectively decomposes the original large Ising problem into smaller ones while retaining the interactions between variables.  As an illustrative case study, we consider the problem of phase shift optimization where a reconfigurable intelligent surface (RIS) with $1$-bit phase resolution is optimized to facilitate the communications.  Extensive results up to $100$ RIS elements through simulators  and realistic emulators verify that the proposed algorithm can achieve over $98\%$ of the optimum performance and is robust against the quantum noise, due to the small number of qubits and the shallow circuits employed. This paves the way for efficiently solving large scale optimization problems in wireless communications using small-scale quantum computers in the NISQ era.
\end{abstract}


%\vspace{-0.4cm}
\section{Introduction}
The sixth-generation (6G)  wireless communications systems will enable a wide range of transformative service scenarios specified in IMT-2030 \cite{IMT-2030}.  %such as immersive communications, hyperreliable low-latency communications, massive communications, ubiquitous connectivity, artificial intelligence and communication and integrated sensing and communication
A key challenge is that many enabling technologies require solving large-scale binary optimization problems, which are  difficult for classical algorithms to handle effectively \cite{Quantum_Zheng}. Relevant problems include channel decoding, maximum likelihood detection in massive multiple-input multiple-output, multiuser detection, subcarrier allocation, phase shift optimization of reconfigurable intelligent surfaces (RISs), and port selection for fluid antennas \cite{Quantum_Krikidis}. Binary optimization belongs to NP-hard problems  and in practice, it is hard to design effective classical algorithms to find even near-optimal solutions as the system scale becomes large.

Quantum computing has emerged as a new approach to address the binary optimization problems in wireless communications by solving quadratic unconstrained binary optimization (QUBO) problems or their equivalent Ising problems. In particular, the quantum approximate optimization algorithm (QAOA)  leverages hybrid quantum computing and classical optimization to solve   Ising problems with potential quantum advantage \cite{QAOA}, \cite{QAOA-advantage}. The main idea of QAOA is to map an  Ising problem to a Hamiltonian whose ground state corresponds to the optimal solution \cite{Quantum_Krikidis}. The main difficulty of running a  large-scale QAOA on quantum devices is that the current Noisy Intermediate-Scale Quantum (NISQ) computers can only support a limited number of qubits and relatively shallow circuits. For instance, most of the existing gate-based quantum computers can only support a few tens of qubits.  This limitation brings the scalability issue of  QAOA when solving real-world large-scale problems in wireless communications.

There has been growing interest  in the  design of decomposition algorithms that can make use of small-scale QAOA on quantum computers to solve large-scale QUBO or Ising problems. A `divide-and-conquer' is proposed  \cite{dc-QAOA} in which a large QUBO problem is partitioned into several sub-QUBO problems and each can be solved by QAOA, and then the sub-solutions are merged to obtain the global solution. A QAOA-in-QAOA (or QAOA$^2$) strategy is introduced in \cite{QAOA2} to optimize the merging processing also using QAOA. However, these methods are designed for sparse problems such as MaxCut where the interactions among variables are limited, and thus are less effective or even not applicable to dense   QUBO problems which are commonly seen in wireless communications. A recent study proposes a `divide-and-conquer' QAOA and a distributed QAOA \cite{distributed_kim} that can handle large-scale dense QUBO problems but the former still faces the scalability issue while the latter requires super-computers to solve a large number of sub-QUBO problems. {In \cite{noiseaware}, a noise-aware distributed QAOA strategy tailored for execution on NISQ hardware is proposed that incorporates error mitigation techniques and optimizes qubit fidelity and gate operations.}

 In this paper, we aim to address the scalability issue of   capacity-limited quantum computing in the NISQ era when applied to wireless communications systems. Specifically, we propose an improved decomposition algorithm to partition a large-scale dense quadratic Ising problem into smaller ones while considering interactions of variables. We choose  QAOA as the example sub-solver but the algorithm is not tied to QAOA, and any improvement in quantum solvers carries over directly.     We apply the proposed algorithm to the optimization of phase shifts of a RIS-assisted wireless communications system with a large number of elements. We carry out comprehensive evaluations using quantum simulators and emulators, and obtain promising results that the proposed algorithm has excellent scalability  and is robust to the quantum noise.

\begin{figure}[!t]
\centering
\includegraphics[width=0.9\columnwidth]{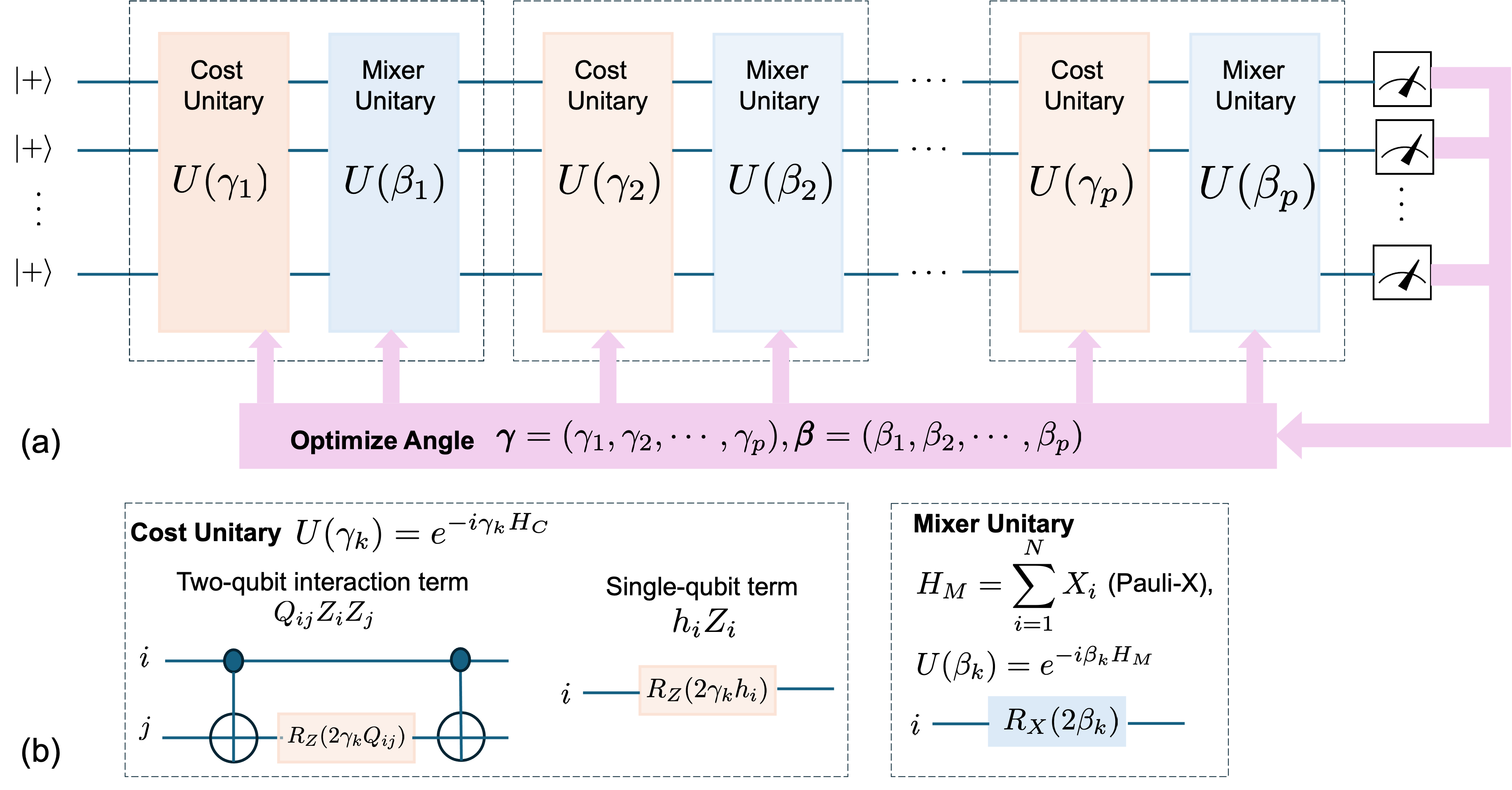}
%\vspace{-0.8cm}
\caption{QAOA architecture. (a) Overall variational framework with alternating cost and mixer unitaries and classical optimization of the parameters $\pmb{\gamma}$ and $\pmb{\beta}$. (b) Gate-level realization of the two unitaries for a QUBO Hamiltonian.}
\label{qaoa_model}
\end{figure}

%\vspace{-0.4cm}
\section{Introduction to QAOA}
The objective function of a standard quadratic Ising minimization problem is defined as
\bea\label{eqn:Ising1}
    f(\qx) \triangleq \qx^T \qQ \qx + \qh^T  \qx , \;\;\; x_i \in \{-1,1\}, \forall i,
\eea
where $\qx$ is an $N$-dimensional    spin variable vector, $\qQ$ is a real upper triangular matrix and $\qh$ is a real vector.

The QAOA is a hybrid quantum-classical variational algorithm designed to solve combinatorial optimization problems such as the Ising model \cite{Quantum_Krikidis, QAOA}. Its architecture is illustrated in Fig.~\ref{qaoa_model}. The key idea is to encode the classical objective function into a cost Hamiltonian whose ground state corresponds to the optimal solution of the optimization problem. For the Ising objective in \eqref{eqn:Ising1}, the cost Hamiltonian is obtained by replacing the classical spin variables with Pauli-$Z$ operators, yielding
\begin{equation}
H_C=
\sum_{i<j}Q_{ij}Z_iZ_j
+
\sum_{i=1}^{N}h_iZ_i,
\end{equation}
where $Z_i$ denotes the Pauli-$Z$ operator acting on the $i$-th qubit. Since the computational basis states are eigenstates of the Pauli-$Z$ operators with eigenvalues $\pm1$, minimizing the expectation value of $H_C$ is equivalent to minimizing the classical Ising objective function.

QAOA begins from the equal superposition state
$|+\rangle^{\otimes N}$, where
$|+\rangle=(|0\rangle+|1\rangle)/\sqrt{2}$,
and alternates between the application of the cost and mixer unitaries for $p$ layers where $p$ is the circuit depth. The mixer Hamiltonian is typically chosen as
\begin{equation}
H_M=\sum_{i=1}^{N}X_i,
\end{equation}
where $X_i$ denotes the Pauli-$X$ operator acting on the $i$-th qubit. The resulting parameterized quantum state is
\begin{equation}
|\psi(\boldsymbol{\gamma},\boldsymbol{\beta})\rangle
=
\prod_{l=1}^{p}
e^{-i\beta_lH_M}
e^{-i\gamma_lH_C}
|+\rangle^{\otimes N},
\end{equation}
where
$\boldsymbol{\gamma}=\{\gamma_1,\ldots,\gamma_p\}$ and
$\boldsymbol{\beta}=\{\beta_1,\ldots,\beta_p\}$
are variational parameters.

As illustrated in Fig.~\ref{qaoa_model}, the quantum processor estimates the expectation value
\begin{equation}
\langle H_C\rangle
=
\langle\psi(\boldsymbol{\gamma},\boldsymbol{\beta})|
H_C
|\psi(\boldsymbol{\gamma},\boldsymbol{\beta})\rangle,
\end{equation}
which serves as the objective function for a classical optimizer. In this work, the Constrained Optimization BY Linear Approximation (COBYLA) algorithm is employed to optimize the parameters $\boldsymbol{\gamma}$ and $\boldsymbol{\beta}$ due to its derivative-free nature and effectiveness for noisy variational quantum circuits.    Owing to its shallow circuits and hybrid optimization framework, QAOA is particularly well suited for NISQ devices and has emerged as one of the most promising quantum optimization techniques for wireless communication applications. Furthermore, the variational nature of QAOA enables the optimization parameters to partially compensate for hardware imperfections and quantum noise, thereby improving robustness on practical quantum processors.

\section{Decomposition-based QAOA and Analysis}

\subsection{Algorithm description}

In this section, we introduce a simple yet effective decomposition method to run the QAOA on  current NISQ devices with relatively small number of qubits. The proposed algorithm is  composed of decomposition and aggregation steps,  and also includes an initial stage and an iteration stage.

   \textit{Decomposition} is a core technique to divide the original large-scale Ising problem with $N$ variables into sub-Isings with $N_s<N$ variables that can be solved by the current NISQ devices reliably. At the same time, we  want to capture the interactions between the sub-Isings in the original dense Ising problem.
 At the iteration stage, the indices of variables are uniformly drawn from $N$ variables such that $N$ variables are divided into groups of size $N_s$ to form the sub-Ising problems. If $N$ is not a multiple of $N_s$, there is a smaller group with the size as the remainder of $N/N_s$.

Ising problems in wireless communications are often fully connected, but existing decomposition methods ignore the interactions of variables between different sub-Ising problems. To better and more efficiently capture the interactions of all variables when forming sub-Ising problems, we propose a novel step that adds the interactions from the rest variables not selected for one sub-Ising problem. Specifically, suppose the set of chosen variable indices is $\mathbb{N}_s$ for the $n$-th Ising problem,   the index $m\in \mathbb{N}_s$ and its variable index in the sub-Ising is $n_s \in [1,N_s]$, then we update the   element of the $\qh_n$ for the sub-Ising problem as follows:
\be\label{eq:Qs}
h_n[n_s] = h_s [m] +  \sum_{k,k  \not\in \mathbb{N}_s } Q_{m,k} s_k,
\ee
where $s_k$ is the current solution to the $k$-th variable. Note that the second linear term is added to capture the interactions with variables not in this sub-Ising. The quadratic  matrix $\qQ_n$ of the sub-Ising problem is formed by choosing elements of the original matrix $\qQ$ whose indices are in $\mathbb{N}_s$.

\textit{Aggregation} aims to produce the complete global solution by integrating the solutions of multiple sub-Ising problems towards minimizing the cost function of
the original Ising problem.
At the iteration stage, we will check whether a block of $N_s$ solutions of a sub-Ising problem reduces the objective function and if so, the  solution to the corresponding block of  variables is updated.

The proposed algorithm is summarized in Algorithm 1.

 \begin{algorithm}
\caption{The Proposed Algorithm}\label{alg:cap}
\begin{algorithmic}[1]
\Require ~~ The original $N\times N$ Ising matrix  $\qQ$ and vector $\qh$, the sub-Ising size $N_s$, where $N_s< N$.
\Ensure   An approximate solution $\qs^*$ that minimizes $\qs^T\qQ\qs + \qh^T \qs$.
\State Initialization: Randomly generate an initial solution $\qs^*$.% (sliding window)
\Repeat ~~(Iteration, $i=1$)
\State Sample $N_s$ indices each time according to the uniform distribution to form $\lceil N/N_s \rceil$ disjoint index groups.
\For  {$n=1:\lceil N/N_s \rceil$}
\State For the $n$-th group of variable indices, form the sub-Ising matrix $\qQ_n$ and vector $\qh_n$  with the adjustment \eqref{eq:Qs}.
\State Solve the sub-Ising problem with $\qQ_n$ and $\qh_n$  using QAOA to get the solution $\qt=\{t_1, \cdots, t_{N_s}\}$.
\State Update the corresponding variable solution in $\qs^*$  using the  solution $\qt$ if it leads to a lower objective function value.
\EndFor
\State $i= i+1$
\Until{Convergence, e.g., $i \le I_{max}$ where $I_{max}$ is a threshold}.
\State Finally perform a local search by repeatedly flipping single variables if it reduces the objective function value.
\State The approximate solution is given by $\qs^*$.
\end{algorithmic}
\end{algorithm}

 \vspace{-0.4cm}
\subsection{Convergence and complexity analysis}
It is easy to see that at the iteration stage, a new block of $N_s$ solutions are only accepted if the objective function value decreases. Therefore, the objective function value is monotonically non-increasing and the algorithm converges to a stable point.

Also note that at the iteration stage, the proposed decomposition intentionally forms smaller disjoint sub-Ising groups without overlapping. Although overlapping groups can help capture the interactions of the variables, it tends to form similar groups during the iteration. While this may be beneficial for a sparse Ising matrix, for dense Ising matrices in wireless communications, the algorithm may easily get stuck at local optima. Instead, we use \eqref{eq:Qs} to capture the interactions of different variables, and together with random grouping, this improves the diversity of decomposition.

 As for the complexity, we first analyze the complexity of solving one sub-Ising problem of size $N_s$ using QAOA with $p$ layers and therefore $2p$ variables to optimize.
To optimize the circuit parameters using  the classical optimization with $2p$ variables,   we employ the COBYLA solver \cite{COBYLA} whose time complexity scales as $\mathcal{O}(p^2)$. Assume the number of iterations by COBYLA is $I_2$,  and then the time complexity is $\mathcal{O}(I_2 p^2)$. The number of gates is $\mathcal{O}(p N_s^2)$, and suppose the number of shots is $S$ where $S=1$ for noiseless statevector simulators. Therefore the time complexity of solving one sub-Ising problem of size $N_s$ using QAOA is $\mathcal{O}(I_2 S p^3  N_s^2)$. Then we count how many sub-Ising problems we need to solve in the proposed algorithm.  At each  iteration, there are $\lceil N/N_s \rceil$ sub-Ising problems and suppose the number of iterations of the proposed algorithm is $I_1<I_{\max}$, so there are $ I_1\lceil N/N_s \rceil$ sub-Ising problems to solve, and the approximate overall time complexity is $\mathcal{O}\left( I_1 I_2 S p^3  N_s  N \right)$.
 Note that if we run QAOA on noisy simulators, because of the exponential cost of statevector simulation, the time complexity of solving  one sub-Ising problem of size $N_s$ is $\mathcal{O}(I_2 S p^3  N_s^2 2^{N_s})$.

%\vspace{-0.4cm}
\section{Case Study: Phase Shift Optimization of RIS}
We consider a RIS-assisted wireless communications system in which a single-antenna transmitter communicates to a single-antenna receiver. The direct link between the transmitter and the receivers does not exist due to obstacles and/or strong shadowing/attenuation, so the  connectivity relies on the  passive RIS equipped with $N$   elements to reflect signals from the transmitter to the receiver. Due to hardware, power and control overhead constraints, the RIS adopts
the binary phase shifts to the incident signals that take values     $\{0,\pi\}$. This effectively multiplies the incoming signal by $+1$ or $-1$, respectively.
Suppose the  channel between the transmitter and RIS is denoted by $\qh\in \mathcal{C}^{N\times 1}$, and the channel from the RIS to the receiver is $\qg\in \mathcal{C}^{N\times 1}$. The RIS phase shift vector is denoted by $\qx\in \mathcal{R}^{N\times 1}$ and each of its elements takes binary values $\{-1,+1\}$.

Assume the transmit signal is $s$, then the received signal at the   receiver can be written as
\bea
    r &=& \qg^T \mbox{Diag}(\qx) \qh s + n,
\eea
where $n\sim \mathcal{CN}(0,N_0)$ denote the additive white Gaussian noise at the receivers with zero mean and variance $N_0$.

Because the phase shift $\qx$ only takes value  $+1$ or $-1$, the received signal to noise ratio (SNR) is expressed as
\be\label{obj:SNR}
    \Gamma =  \qx^T \qR \qx,
\ee
where
    \be
    \qR = \frac{P {Re}\left(\mbox{Diag}(\qh)\qg\qg^\dag\mbox{Diag}(\qh^\dag)\right)}{N_0}
\ee
is a symmetric matrix, $P$ is the transmit power, and $Re(\cdot)$ is the operator that takes the real part of the input.

The problem of interest is to maximize the received SNR by optimizing the RIS phase shifts, i.e.,
\bea\label{prob:Ising}
   \min_{\qx\in \{-1,1\}^N} && -\qx^T \qR\qx.
\eea

The problem \eqref{prob:Ising} is an Ising problem.  Algorithm 1 can then be applied to solve   \eqref{prob:Ising} directly.

%\vspace{-0.2cm}
\section{Results and Discussions}

In this section, numerical simulations are carried out to evaluate the performance  of the proposed decomposition QAOA by using both quantum simulators and emulators.

For the communications system, the distance between the transmitter and the RIS is $3$ m.  The receiver is uniformly  located within a distance ranging in $(5, 30)$ m from the RIS.
The path-loss propagation exponent is $2$.
Because of the relatively short distance between the RIS and the transmitter/receiver, the line-of-sight (LOS) signal dominates the transmission and therefore the Rician fading is used to model the small-scale fading for both channels. Hence, $\mathbf{h}$ is composed of the  LOS  part $\mathbf{h}^{LOS}$ and the non-LOS (NLOS) part  $\mathbf{h}^{NLOS}$ as follows
\begin{align}
	\mathbf{h} &= \sqrt{\frac{K}{1+K}} \mathbf{h}^{LOS}_k + \sqrt{\frac{1}{1+K}} \mathbf{h}^{NLOS}_k,
\end{align}
where $K=5$ dB is the Rician factor.  Rayleigh fading is adopted for the NLOS signal, $\mathbf{h}^{NLOS}_k\in\mathbb{C}^{N\times 1}$  and each of its elements is a   complex Gaussian random variable with zero mean and unit variance. In a similar way, we define the wireless channel $\mathbf{g}$ between the RIS and the receiver. Unless otherwise specified, it is further assumed that the transmit power is $20$ dBm, the noise power is  $-60$ dBm, and  100 channel realizations are used to produce the results.

The depth of the QAOA circuit  is chosen as $p=2$. Circuit parameters are initialized randomly and optimized with the COBYLA optimizer with maximum 50 iterations. The maximum number of iterations is set to $I_{max}=30$ in Algorithm 1. For noise-less and noisy simulators, we use PennyLane \cite{pennylane} and IBM Qiskit's Aer, respectively. The numbers of shots for optimization   and measurement are both set to 1,000. The bit string with the highest probability count is chosen as the approximate solution.  We also use emulators, which utilize the calibration data from  real quantum computers, to evaluate the performance of Algorithm 1. Emulators gives results most close to those from running on real quantum computers, so can be used as an indicator of feasibility of the proposed algorithm.

The proposed algorithm is compared with the following schemes when appropriate:
\begin{itemize}
  \item  The benchmark optimal SNR is obtained by using the   algorithm in \cite{linear}.
  \item The original QAOA without decomposition. This is possible only for small and medium values of $N$ because the simulation complexity is exponential.
   \item The  QAOA$^2$  decomposition method in \cite{QAOA2}.
  \item dq-QAOA in \cite{distributed_kim} which randomly samples and solves one sub-QUBO problem at each iteration without \eqref{eq:Qs}.
\end{itemize}

We first investigate the effect of the number of sub-Ising size $N_s$ and results are show in Table \ref{tab:subsize} for a RIS with $N=36$ elements. We can see that when $N_s$ varies from 4 to 10,  the normalized SNR results are all close to the optimal SNR.  Note that given the number of qubits and fidelity constraints of quantum hardware, as $N_s$ increases, it is more likely to have quantum errors, and therefore lower the quality of the obtained solution. Usually $N_s$ is selected empirically. From results in Table I, to balance the efficiency and quality of solution, we choose $N_s$ = 8 in the rest of the study, unless otherwise specified.

%\vspace{-0.3cm}
\begin{table}[h]
 \scriptsize
\centering
\caption{The effect of the sub-Ising size on the normalized SNR, $N=36$.}
\label{tab:subsize}
\begin{tabular}{ |l|l|l|l|l|l|  }
\hline
      $N_s$                    & 4    & 6      & 8      & 10 & 12    \\ \hline
           %  0.9985  & 0.9989  & 0.9925 & 0.9925 & 0.9995 \\ \hline  solve QUBO
          &  0.9991  & 0.9954&   0.9990&   0.9984&   0.9684\\ \hline %  solve Ising
\end{tabular}
\end{table}
%\vspace{-0.3cm}
 \begin{table}[h]
 \scriptsize
\centering
\caption{The effect of the number of RIS elements, $N$ on normalized SNR.}
\label{tab:N}
\begin{tabular}{ |l|l|l|l|l|l| }
\hline
      $N$                    & 12    & 16      & 20      & 24 & 36  \\ \hline
      Original QAOA      &  1 & 1&1& 1&  $-$  \\ \hline
       %Proposed      &  1 & 0.9836&1& 1& 0.9925  \\ \hline
        Proposed      &  1 & 0.9836 &0.9820& 0.9997& 0.9990  \\ \hline
        Proposed (no flipping)     &  1 & 0.9833 &0.9814& 0.9997& 0.9990  \\ \hline
      dq-QAOA  \cite{distributed_kim}    &  0.9975 & 0.9718& 0.9630&  0.9933  &   0.9336   \\ \hline
       QAOA$^2$ \cite{QAOA2} & 0.9014 & 0.8438& 0.8386&  0.8110 &  0.8084  \\ \hline
       $N$               & 60& 70& 80& 90& 100 \\ \hline
       Proposed   & 0.9844   & 0.9869&  0.9973& 0.9914& 0.9892   \\ \hline
       Proposed (no flipping)  & 0.9707 & 0.9869&  0.9973& 0.9914& 0.9891   \\ \hline
       dq-QAOA  \cite{distributed_kim}    & 0.9503   &0.8896& 0.8656 &  0.8924 & 0.9238 \\ \hline
       QAOA$^2$ \cite{QAOA2}    & 0.7433   &0.7322& 0.6918 &  0.6804&  0.6497 \\ \hline
\end{tabular}
\end{table}

 \vspace{-0.3cm}
 \begin{table}[h]
 \scriptsize
\centering
\caption{Running time vs the number of RIS elements  $N$.}
\label{tab:time}
\begin{tabular}{ |l|l|l|l|l|l| }
\hline
      $N$                    & 12    & 16      & 20      & 24 & 36  \\ \hline
        Time (s)       &  8 & 12 &15& 20& 29  \\ \hline
       $N$               & 60& 70& 80& 90& 100 \\ \hline
       Time (s)    & 50  & 57&  68& 75& 82   \\ \hline
\end{tabular}
\end{table}

Next we study the scalability of the proposed  algorithm by increasing the number of RIS elements $N$. As the results in Table \ref{tab:N} show, the performance of the proposed algorithm scales very well and even when $N=100$, the performance is still very close to the optimum. The performance of the decomposition method \cite{distributed_kim} degrades from $N=36$ mainly because it ignores the strong interactions between variables when forming a sub-Ising problem. QAOA$^2$ performs poorly because it is designed for solving a sparse QUBO problem.  We also show the performance of the proposed algorithm without the final step of local search or flipping, and it is verified that this step does not have significant effect. We observe that for varying $N$, the algorithm consistently terminates within $I_{max}=4$ to 10  iterations, executing at most $I_{max}\times \lceil N/N_s\rceil$ sub-Ising solves per iteration. We   report the running time for varying $N$ using the PennyLane simulator on an  Intel i7-9700K CPU in Table \ref{tab:time}.

We then investigate the noise effect using the   Qiskit's Aer-Simulator. We explicitly consider the depolarizing errors for single-qubit and two-qubit gate, which are denoted as $p_1$ and $p_2$, respectively.
 When a depolarizing error occurs, a random Pauli-$(I, X, Y, Z)$ is applied to each qubit. For the single-qubit gate,   the depolarization leaves the status of a qubit unchanged with the probability $1-p_1$, and applies $X$, $Y$ or $Z$ gate each with the equal probability $\frac{p_1}{3}$.  For the two-qubit gate,  the depolarization leaves the status of a qubit unchanged with the probability $1-p_2$, and apply the combination of two gates (except the two-identity case) uniformly at random.
For typical trapped-ions quantum computers, $p_1$ is below $10^{-4}$ and $p_2$ is below $10^{-3}$; while for superconducting quantum computers, $p_1$ is below $10^{-3}$ and $p_2$ is between $10^{-3}$ and $10^{-2}$ \cite{noise}. We consider several combination scenarios of $(p_1,p_2)$ ranging from the state of the art low noise (0.001, 0.01), to high noise  (0.005, 0.05)  and heavy noise (0.3, 0.3) cases. Results are shown in Table \ref{tab:simulator} for $N=16$ and $24$. It is seen that for the proposed algorithm, the results are surprisingly  robust and even heavy noise has little or no effect on the normalized SNR. With a higher $N_s=10$ and in the heavy noise case, we observe a slight performance degradation.  We also show the result of the original QAOA for $N=16$ without decomposition and in this case, we can see clear performance loss as the $p_1$ and $p_2$ noises increase. This can be explained by the fact that the proposed algorithm only employs a small number of qubits and shallow circuit which make it resilient against the quantum noise. An in-depth study is provided later.

%\vspace{-0.3cm}
\begin{table}[h]
 \scriptsize
\centering
\caption{The effect of the quantum noise on the normalized SNR.}
\label{tab:simulator}
\begin{tabular}{ |l|l|l|l|l| }
\hline
      Error case   ($p_1, p_2$)                  & (0.0, 0.0)    & (0.001, 0.01)    & (0.005, 0.05)      & (0.3, 0.3)   \\ \hline
        $N=24$        &  1  & 1 &  1  &  0.9997     \\ \hline
   % Proposed  ($N=24, N_s=10$)       &  0.9896  &  0.9935  &  0.9941   &   0.9800       \\ \hline
        $N=16$       &  0.9836   & 0.9836 &0.9836  &  0.9836  \\ \hline
       \scriptsize{$N=16, N_s=10$}        &  0.9896  &  0.9836  &  0.9836  & 0.9539   \\ \hline
    %Proposed  {\scriptsize{($N=16, N_s=12$}) }      &  0.9997  &  1  &  0.9994  & 0.9964  \\ \hline
    Original  ($N=16$)      & 1      & 0.9937  &  0.8901  & 0.8185    \\ \hline
\end{tabular}
\end{table}
%\vspace{-0.3cm}
 \begin{table}[h]
 \scriptsize
\centering
\caption{The  normalized SNR on quantum emulators.}
\label{tab:emulator}
\begin{tabular}{ |l|l|l|l|l| }
\hline
      $N$                    & 12    & 16      & 20      & 24   \\ \hline
       IBEX    & 1 & 0.9836 &  0.9997 &     1 \\ \hline
       Garnet  & 1  & 0.9836 &  0.9997  &   1 \\ \hline
\end{tabular}
\end{table}

We then evaluate  the performance of Algorithm 1 on two quantum emulators, IBEX and Garnet, by using their real calibration data downloaded from Amazon Braket.   IBEX is a 12-qubit, room-temperature trapped-ion quantum computer with all-to-all connectivity.  IQM Garnet is a high-fidelity 20-qubit quantum processing unit (QPU) based on superconducting transmon qubits. Results in Table \ref{tab:emulator}, when $N$ varies from 12 to 24, show similar performance as the case without noise in Table \ref{tab:N}. This verifies the robustness of the proposed algorithm on quantum emulators and potentially   on   quantum computers.

To better understand the robustness of the proposed algorithm, we further investigate the performance of original problem for $N=8$ with circuit depth of $p=3$. We assume that the noise $p_1 = \frac{p_2}{10}$, which is roughly the case for both  trapped-ions and superconducting quantum computers. For each value of $p_2$, 200 trials are run to get the average results, shown in Table \ref{tab:N8-12}. As can be seen when $p_2$ increases from 0 to 0.3, the probability of finding the optimal solution reduces but even when $p_2=0.3$, QAOA can still find the optimal solution with a probability of $26.5\%$.  This also explains the results in Table \ref{tab:simulator} that heavy noise does not affect the performance of Algorithm 1. %The same result is also shown in Table \ref{tab:N8-12} for $N_s=10$ with a much smaller probability of finding the optimal solution.
In Table \ref{tab:N8}, we   present the values of optimized circuit parameters $\{\gamma_1,\gamma_2,\gamma_3\}$ and $\{\beta_1,\beta_2,\beta_3\}$. It is interesting to notice that the QAOA actually adapts to the different noise levels - while some parameters such as $\beta_2$ and $\beta_3$ change dramatically when $p_2$ varies, some other parameters such as $\gamma_2$ and $\gamma_3$ are less sensitive to the noise. Therefore, the robustness of QAOA is attributed to the small number of reliable qubits, shallow circuit, and adaptation of optimization parameters.
\vspace{-0.5cm}
\begin{table}[h]
 \scriptsize
\centering
\caption{The effect of the quantum noise on the probability of optimality, $p=3$.}
\label{tab:N8-12}
\begin{tabular}{ |l|l|l|l|l|l|l|l| }
\hline
      $p_2$       & 0     & 0.005   & 0.01   & 0.05   & 0.1 & 0.2     & 0.3  \\ \hline
      $N_s=8$   &   86.5\% & 73.5\% & 44.5\% & 35.0\%  &  32.5\%  & 29.0\% & 26.5\%      \\ \hline
     %   $N_s=10$   &   70.5\% & 36.5\% & 19\% & 23.5\%  & 17.0\%  & 16.5\% & 16.5\%      \\ \hline
      %  $N_s=12$ & 14.0\% & 11.0\% & 2.5\% & 3.0\%  & 2.5\%  & 3.5\% & 1.5\%     \\ \hline
\end{tabular}
\end{table}

\begin{table}[h]
 \scriptsize
\centering
\caption{The effect of the quantum noise on the normalized SNR, $N=8$, $p=3$.}
\label{tab:N8}
\begin{tabular}{ |l|l|l|l|l|l|l|l| }
\hline
      $p_2$       & Opt. \%   & $\gamma_1$   & $\gamma_2$      & $\gamma_3$  & $\beta_1$   & $\beta_2$      & $\beta_3$    \\ \hline
        0   &   86.5\% &0.9896 & 4.1892 &2.2677  & 1.2257   &1.5084 &-0.0463      \\ \hline
        0.005 & 73.5\% & 1.3137 & 4.1990 & 2.1026 &  1.2186 &  1.4022 &  -0.0598 \\ \hline
        0.01 & 44.5\% &  2.2177 & 4.2582 & 2.3405 & 1.2288& 1.3917& 0.1322 \\ \hline
        0.05 & 35.0\% & 2.1180&  3.9756 & 2.2940 &   0.8702 & 0.2651 & 1.2118  \\ \hline
        0.1 & 32.5\% & 2.2764&  2.9259 &  2.3931 &  1.9435&  0.2399 &  0.0292 \\ \hline
        0.2 & 29.0\% & 1.1850 & 3.0012 & 3.2059 & 0.9391&  1.2459 & 0.2755\\ \hline
        0.3 & 26.5\% & 1.1970& 3.9772 & 3.3218 &  0.9231 & 0.3385 & 0.2501\\ \hline
\end{tabular}
\end{table}
\vspace{-0.5cm}
\section{Conclusions}
In this paper, we have proposed an algorithm to solve large-scale dense Ising problems in wireless communications using smaller quantum computers. It is based on an effective decomposition that takes into account the strong interactions among variables. We apply the proposed algorithm to solve the large-scale phase shift optimization for RIS systems with binary resolution. We have carried out comprehensive evaluations and analysis of the proposed algorithm  on simulators and emulators with   realistic quantum noise data. The results are promising in terms of both solution quality and robustness against the quantum noise. Our proposed algorithm can be implemented either on distributed quantum computers in parallel, or it can be running sequentially on a single quantum computer. This provides a feasible and practical approach to achieve the benefits of hybrid quantum-classical optimization for wireless communications in the NISQ era.

\end{document}